\documentclass[sigconf,nonacm]{acmart}
\usepackage{booktabs,tabularx,array,graphicx,multirow}
\usepackage{tikz}
\usetikzlibrary{arrows.meta,positioning,fit}
\newcolumntype{Y}{>{\raggedright\arraybackslash}X}
\setcopyright{none}
\renewcommand\footnotetextcopyrightpermission[1]{}

\begin{document}
\title{Sensitive Benchmark, Inert Patches: A Positive-Controlled Replay of Budgeted LLM Agents for Repository Performance Optimization}
\author{Prashant Kumar Pathak}
\email{prashant.pathak@ieee.org}

\begin{abstract}
Negative results for LLM performance-optimization agents are hard to interpret. When no submitted patch is accepted as faster, the agent may have produced weak patches, or the measurement pipeline may be unable to detect real speedups. We separate these explanations in a controlled case study built on a positive-controlled replay. We re-executed every changed submission from two campaigns of a budgeted repository agent (Qwen2.5-Coder-7B-Instruct, five SymPy optimization tasks adapted from SWE-fficiency) alongside three controls per task: the historical upstream fix, the unchanged code, and a deliberately broken patch. Each was timed under two endpoints, fresh process invocation and a warmed in-process worker, with ten paired blocks and familywise-adjusted bootstrap intervals (150 assessments, about 50 hours of measurement). On four of five tasks the pipeline verifies the upstream fix (1.20$\times$ to 5.50$\times$ under fresh invocation) and rejects both negative controls; given the observed control noise, the smallest speedup its decision rule would verify is 1.06$\times$ to 1.07$\times$. None of the 60 agent submissions is verified on either endpoint. For the 31 oracle-passing submissions in the control-host primary analysis, on the four sensitive tasks, every interval upper bound is below 1.03$\times$; the 11 oracle-passing submissions from a second host without its own controls, reported separately, behave the same, and none of the 42 is significantly faster than 1.01$\times$ on any partition even without multiplicity correction. The patches explain the null result. The task statement named the file to change, and every submission edits it, but only 3 of 60 edit a function that the upstream fix changes and only 4 read the code it changes. The median diff is two lines; 18 pass the oracle with no measurable timing effect while only renaming a definition or adding comments; on one task 12 of 13 edit a function the workload never calls, five introducing bugs the workload oracle cannot see. The agent's own judgments generally agree: of 54 reports the model wrote itself, 53 say ``not improved,'' each after benchmarking the candidate. An interface correction cut the action-error share from 62.3\% to 16.2\% and removed retry loops without producing any speedup. Finally, on three of the four sensitive tasks the two endpoints measure the same absolute savings but very different ratios, because fresh invocation adds about 1.5\,s of per-process overhead; if the removable work is the same under both endpoints, the configured 1.05$\times$ threshold corresponds to warmed-workload speedups of 1.05$\times$ to 1.29$\times$ on three tasks, and more on a fourth where that assumption fails. We propose a reporting checklist: positive controls, minimum verifiable effects, effect-size bounds, timing-boundary decomposition, and oracle coverage.
\end{abstract}

\maketitle

\section{Introduction}
Coding agents are increasingly evaluated on repository-level performance work: given a slow codebase and a workload, produce a correct patch that runs measurably faster \cite{garg2025perfbench,ma2026swefficiency,he2026sweperf,cui2026perfopt,sehgal2026formulacode}. Such evaluations report how often an agent's patch is accepted as faster. A low acceptance count, however, has two very different explanations. Either the patches do not make the code faster, or the measurement pipeline cannot detect improvements of the size that matters. Timing is noisy, especially on shared cloud hardware \cite{laaber2019cloud}; setup choices bias results \cite{mytkowicz2009wrong}; and the boundary of what is timed (process startup, imports, serialization, warm state) can swamp or inflate a change. Without evidence that the pipeline accepts known-good patches and rejects known-bad ones, a negative result is uninterpretable, and a positive one is hard to compare across studies.

Experimental sciences resolve this ambiguity with controls. A positive control is a treatment known to produce the effect; if the assay fails to detect it, the assay is broken and negative results are void. Software engineering uses the same idea when it seeds known faults to measure test-suite adequacy \cite{jia2011mutation}. Performance evaluations of coding agents have an obvious positive control available, the historical expert patch that such benchmarks already store. Benchmark builders already use it this way during curation: SWE-fficiency keeps only tasks whose expert patch beats twice the measurement standard deviation \cite{ma2026swefficiency}, and Chen et al.\ replay 740 reference patches on four machine types and find that many no longer show a valid gain \cite{chen2026reliability}. This study combines such checks with the interpretation of one agent's results: a per-task, per-endpoint gate that also includes negative controls (unchanged code and a broken patch), applied before a null result is attributed to the agent, together with bounds on how large the agent's effects could be. The cited studies do not report this combination; we demonstrate what it reveals in one configuration.

This paper turns an inconclusive negative result into an interpretable one. We start from two campaigns of a budgeted repository-optimization agent built on Qwen2.5-Coder-7B-Instruct \cite{hui2024qwen}, evaluated on five SymPy tasks \cite{meurer2017sympy} adapted from SWE-fficiency \cite{ma2026swefficiency}. The campaigns produced 88 retained episodes; the agent reached the validation service in 38 of them, and none of the 38 in-loop assessments verified an improvement. Two questions were left open: whether the measurement could detect a real speedup at all, and what final held-out evaluation would have shown, since the campaigns ended before final outcomes were retrieved.

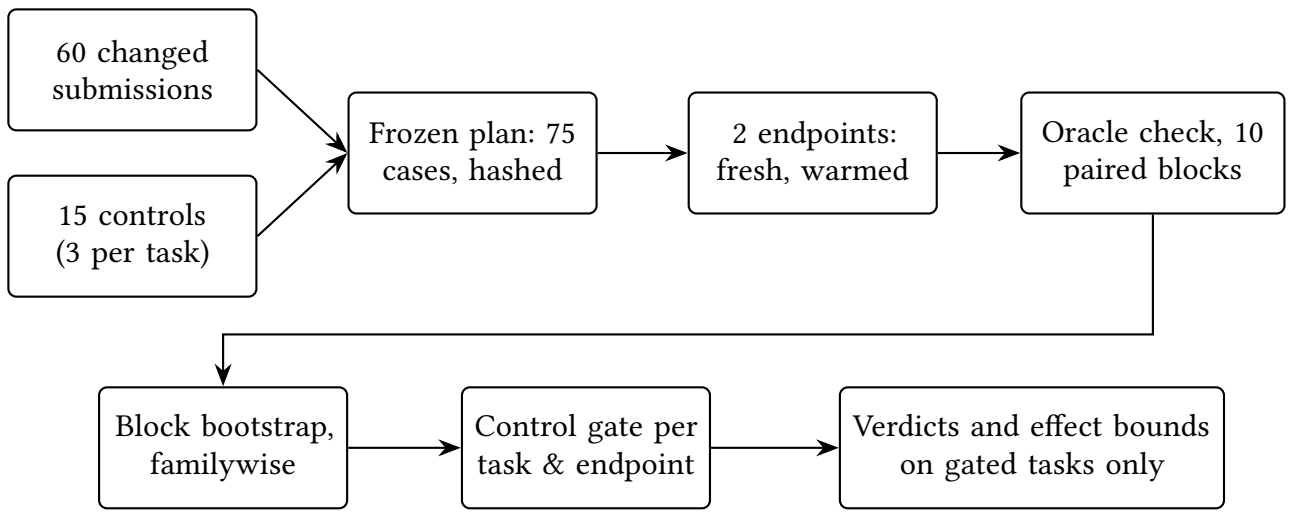
\begin{figure}[t]
\centering
\begin{tikzpicture}[font=\scriptsize,
  box/.style={draw, rounded corners=1.5pt, align=center, inner sep=2pt, minimum height=8mm, text width=15mm},
  arr/.style={-{Stealth[length=1.5mm]}, thin}]
\node[box] (sub) at (0,0.55) {60 changed submissions};
\node[box] (ctl) at (0,-0.55) {15 controls (3 per task)};
\node[box] (plan) at (2.25,0) {Frozen plan: 75 cases, hashed};
\node[box] (end) at (4.5,0) {2 endpoints: fresh, warmed};
\node[box, text width=16mm] (meas) at (6.75,0) {Oracle check, 10 paired blocks};
\node[box] (boot) at (0.6,-1.95) {Block bootstrap, familywise};
\node[box] (gate) at (3.0,-1.95) {Control gate per task \& endpoint};
\node[box, text width=24mm] (out) at (5.95,-1.95) {Verdicts and effect bounds on gated tasks only};
\draw[arr] (sub.east) -- (plan.west); \draw[arr] (ctl.east) -- (plan.west);
\draw[arr] (plan) -- (end); \draw[arr] (end) -- (meas);
\draw[arr] (meas.south) -- (meas.south |- 0,-1.2) -| (boot.north);
\draw[arr] (boot) -- (gate); \draw[arr] (gate) -- (out);
\end{tikzpicture}
\caption{Positive-controlled replay. Every changed submission and three controls per task are frozen into a hashed plan, measured under two endpoints, and interpreted only on tasks whose controls pass.}
\Description{Flow diagram: campaign archives and task controls feed a frozen plan; the plan is measured under fresh and warmed endpoints; an oracle check and paired-block bootstrap produce intervals; a per-task control gate decides which verdicts are interpreted.}
\label{fig:protocol}
\end{figure}

We answer both with a frozen, positive-controlled replay (Figure~\ref{fig:protocol}). For each task we replay the historical upstream fix (positive control), the unchanged code, and a deliberately broken patch (negative controls), together with all 60 changed agent submissions, on every workload partition including the hidden final partitions. Each case is measured under two timing endpoints. A task supports conclusions only if its controls behave as expected. We then analyze the replay's sensitivity, what the agent changed and read, and how the timing boundary shapes the numbers.

\textbf{Research questions.}
\textbf{RQ1} Can the measurement pipeline detect known speedups and reject known non-improvements, and what is the smallest effect it can verify?
\textbf{RQ2} Do any agent submissions achieve the configured 1.05$\times$ speedup on held-out workloads, and how large could their effects be?
\textbf{RQ3} What did the agent change, and did it find the code that matters?
\textbf{RQ4} How did the agent spend its budget, and how did an interface correction change that?
\textbf{RQ5} How does the choice of timing endpoint change the conclusions?

\textbf{Findings.} The instrument is sensitive on four of five tasks: it verifies upstream fixes of 1.20$\times$ and more under fresh invocation, rejects both negative controls, and, given the noise observed in its unchanged-control runs, would have verified a uniform speedup above 1.06$\times$ to 1.07$\times$. Every oracle-passing submission on those tasks measured on the control host (31) is bounded below 1.03$\times$, and so are the 11 from the second host. The agent was told which file to edit and edited it, but rarely touched or read the functions that the upstream fix changes; its patches are tiny and often inert, and in its own reports it almost always judged them not improved. Fixing the interface removed retry loops without changing this outcome. On three of the four sensitive tasks, fresh invocation and warmed execution agree on absolute savings but differ by orders of magnitude in ratios, so a single ratio threshold encodes very different demands on different tasks.

\textbf{Contributions.}
(1) A positive-controlled replay protocol for agent performance studies, with per-task control gates, two timing endpoints, frozen plans, and fingerprinted per-assessment records (Section~\ref{sec:protocol}).
(2) Evidence that the null result is a property of the patches, not the instrument, quantified by minimum verifiable speedups, effect-size bounds, threshold sweeps, and block-count stability (RQ1, RQ2).
(3) A deterministic diagnosis of the 60 submissions at file, function, and reading level. Function-level mislocalization is already documented by SWE-fficiency \cite{ma2026swefficiency}; we add that here the file was named in the task statement and that the agent's traces show it rarely even read the code the expert patch changes (RQ3).
(4) A trajectory analysis showing short episodes, model-written judgments that generally agreed with measured outcomes, and an interface correction that fixed interaction failures but not optimization (RQ4).
(5) A decomposition of endpoint disagreement into a per-process overhead, which converts a fixed ratio threshold into task-specific workload demands (RQ5), and a reporting checklist (Section~\ref{sec:discussion}).
(6) Scripts that recompute every reported number from fingerprinted records.

The study is small: one model, one interface, one repository, five tasks, and 60 submissions that are repeated observations on those five tasks rather than independent tasks. We present it as an audited case study. We do not claim that 7B models cannot optimize code in general. Our claims concern how to tell instrument failure from agent failure, and what that distinction shows for this configuration.

\section{Why a Null Result Is Ambiguous}
\label{sec:model}
Consider a workload whose measured time under a given timing boundary is $t = c + w$, where $w$ is the work that a patch can change and $c$ is everything else inside the boundary: interpreter startup, imports, input parsing, output serialization, and container overhead. A patch that removes $\Delta$ seconds of work produces the measured speedup
\begin{equation}
s = \frac{c + w}{c + w - \Delta}.
\label{eq:speedup}
\end{equation}
An evaluation declares the patch an improvement if a lower confidence bound on $\log s$ exceeds $\log\tau$ for a threshold $\tau$ (here 1.05). A ``not verified'' outcome can therefore arise in four ways:
\begin{enumerate}
\item \emph{Small effect}: the patch removes little work ($\Delta$ small). This is the agent explanation.
\item \emph{Dilution}: the boundary includes a large overhead ($c \gg w$), so even a large relative change in $w$ yields $s$ near 1.
\item \emph{Noise}: run-to-run variation is large relative to $\log\tau$, so intervals are too wide to clear the threshold.
\item \emph{Coverage}: the workload does not exercise the code that a good patch would change, so $\Delta = 0$ for every patch.
\end{enumerate}
Only the first is a finding about the agent. The other three are properties of the instrument and the task. A reference patch known to remove substantial work tests (2) to (4) jointly: if it is verified, the boundary, noise, and workload coverage are adequate for effects of its size. An unchanged control estimates the false-positive behavior of the decision rule, and a broken patch checks that the correctness oracle is active. Equation~\ref{eq:speedup} also shows why the timing boundary matters even when all four conditions are favorable: the same $\Delta$ yields different ratios under boundaries with different $c$. We return to this in RQ5.

\section{Related Work}
\textbf{Repository agents.} SWE-bench evaluates repository changes from issue descriptions \cite{jimenez2024swebench}. SWE-agent shows that the agent--computer interface strongly affects outcomes \cite{yang2024sweagent}; AutoCodeRover adds structure-aware search \cite{zhang2024autocoderover}; Agentless separates localization, repair, and validation \cite{xia2024agentless}; OpenHands provides an extensible agent platform \cite{wang2025openhands}. Our interface findings (RQ4) agree that interface design is a first-order factor, and our localization analysis (RQ3) separates file-level from function-level localization, a distinction that matters when the task statement already names the file.

\textbf{Performance-optimization benchmarks.} PIE studies performance-improving edits and addresses measurement variance \cite{shypula2024pie}. PerfBench, SWE-fficiency, and SWE-Perf evaluate repository-level optimization \cite{garg2025perfbench,ma2026swefficiency,he2026sweperf}. FormulaCode pairs mined bottlenecks with expert patches and many community workloads and frames optimization as multi-objective \cite{sehgal2026formulacode}. PERFOPT-Bench scores verified speedups with hidden correctness tests and trajectory audits, and notes that large raw speedups can come from benchmark-specific shortcuts \cite{cui2026perfopt}. KernelBench targets GPU kernels \cite{ouyang2025kernelbench}. These benchmarks compare agents against expert patches; we instead use expert patches as instrument controls, asking whether a null result can be attributed to the agent at all.

\textbf{Checking performance claims.} Chen et al.\ replay the reference patches of 740 tasks from GSO, SWE-Perf, and SWE-fficiency across four Google Cloud machine types and three rounds, and find that many tasks lose their original validity under machine variation, so that machine noise can be mistaken for patch effects \cite{chen2026reliability}. This is the closest prior work: like us, they use expert patches as checks on the measurement. Our study differs in scope and use. Chen et al.\ audit whole benchmarks across hardware; we gate one agent's results task by task and per timing endpoint, add unchanged-code and broken-patch negative controls, bound the effects of failing submissions, and decompose the timing boundary. Below the Stopwatch checks agent performance claims against lower-level kernel evidence \cite{sehgal2026below}. Merged, Not Measured studies 1,262 agent-fixed performance issues and finds, on re-execution of 30 merged fixes, that many show no significant gain or change behavior on untested inputs \cite{qi2026merged}. Our results complement theirs from the opposite direction: rather than re-measuring accepted fixes, we re-measure rejected submissions under positive controls, and we also find edits that change behavior outside the tested path (RQ3).

\textbf{Measurement methodology.} Georges et al.\ and Kalibera and Jones establish rigorous benchmarking practice \cite{georges2007rigorous,kalibera2013rigorous}, and Mytkowicz et al.\ show that innocuous setup choices can bias results \cite{mytkowicz2009wrong}. Laaber et al.\ quantify the variability of microbenchmarks on cloud instances \cite{laaber2019cloud}, and duet benchmarking runs baseline and candidate together to cancel shared interference \cite{bulej2020duet}; our paired, order-randomized blocks follow the same logic at the block level. Barrett et al.\ show that warm-up behavior is often not the steady state that benchmarks assume \cite{barrett2017warmup}, which motivates reporting more than one endpoint. We use a block bootstrap \cite{efron1979bootstrap} and follow the statistical-reporting arguments of Agarwal et al.\ \cite{agarwal2022precipice}. Seeded faults are the established way to check that a test suite can detect what it should \cite{jia2011mutation}; reference patches play the same role for performance measurement.

\textbf{Agent evaluation and verification.} Kapoor et al.\ argue for cost-aware, holdout-respecting agent evaluation \cite{kapoor2024agents}. Verifier-guided search and compute allocation \cite{cobbe2021verifiers,lightman2023verify,snell2024compute} and recent agent verifiers \cite{zhang2026veriharness,sun2026verifier,lee2026trust} motivated the budgeted validation design of the original campaigns. Adaptive holdout reuse can overfit \cite{dwork2015holdout}; our replay evaluates partitions never exposed to the agent. Test-suite strength limits correctness claims \cite{liu2023evalplus}, which RQ3 illustrates concretely. Work on self-correction finds that models often cannot judge their own outputs without external feedback \cite{huang2024selfcorrect}; in our setting the agent had measured feedback, and its self-reports were consistent with it (RQ4).

\section{Study System}
\subsection{Tasks and workloads}
Five tasks come from pinned SymPy revisions associated with SWE-fficiency records (Table~\ref{tab:tasks}). Each task has a workload adapter, a host-side oracle that compares canonicalized outputs with independently computed expected values, and four workload partitions: development (visible to the agent), validation (accessible only through a validation service), and two hidden final partitions, same-regime and shifted-regime. Each partition holds one workload case; the final-same case is a larger instance of the development regime, and the shifted case changes the input regime (for example, a non-identity rectangular matrix, free bracelets over three colors, a negative diagonal, or larger prime indices). The configured objective is a speedup of at least 1.05$\times$ on every partition with no protected regression above 5\%. Tasks were selected for tractable dependencies and checkable outputs before any agent outcome was observed; they are a convenience sample.

Each task's objective text names the source file or files that the upstream fix changes (for example, ``Relevant code: sympy/matrices/common.py'') and asks the agent to read the adapter to understand the measurement boundary. File-level localization was therefore given, not discovered; we evaluate localization at the function level (RQ3).

\begin{table}[t]
\caption{Tasks. Ref.\ lines: changed lines in the upstream patch's Python files. Base time: median unchanged-code time on the development case under fresh invocation and under the warmed endpoint. Subm.: replayed changed snapshots (first / corrected campaign).}
\label{tab:tasks}
\centering\small
\setlength{\tabcolsep}{2.4pt}
\begin{tabular}{llrrrr}\toprule
Task & Workload (function fixed upstream) & Ref. & \multicolumn{2}{c}{Base time (s)} & Subm.\\
 & & lines & fresh & warm & \\\midrule
21006 & Matrices (\texttt{eye}, \texttt{zeros}) & 18 & 2.14 & 0.45 & 7/15\\
24313 & Necklaces (\texttt{necklaces}) & 25 & 8.15 & 6.63 & 0/9\\
26057 & Charpoly (\texttt{\_charpoly}, \texttt{atoms}) & 12 & 2.93 & 1.43 & 10/0\\
26710 & Prime counting (\texttt{\_primepi}) & 32 & 1.52 & 0.0002 & 13/0\\
27051 & $n$th prime (\texttt{prime}) & 95 & 1.83 & 0.18 & 6/0\\\midrule
 & & & & & 36/24\\\bottomrule
\end{tabular}
\end{table}

\subsection{Agent and campaigns}
The agent uses Qwen2.5-Coder-7B-Instruct served in BF16 by vLLM \cite{kwon2023vllm} with a 16,384-token context. A JSON action interface supports listing a directory, bounded reading of a line range, literal search within a file, exact-text replacement, functional checks, development benchmarking, validation, and submission with a report that states whether the agent believes the candidate improved, did not improve, or is uncertain. Each episode is limited to 40 actions, 900\,s of wall time, 1,800 CPU-reservation seconds, and one normalized token-accounting unit. Six configurations vary instructions (general or performance-focused) and the fraction of budget reserved for validation (none, 20\%, or 40\%, measured on development or on the separate validation partition), with three seeds, for 90 scheduled episodes per campaign.

Two campaigns ran sequentially. After the first, we corrected the interface: unique basenames resolve to repository paths, ambiguous matches are rejected, and a failed exact replacement returns contextual guidance. The corrected campaign is therefore a bundled, non-randomized change. Both campaigns were interrupted; 59 and 29 episodes have complete, checksum-verified archives (the analysis cohort). Retention was determined by archive availability, not by outcome. Of the 88 retained episodes, 60 ended with changed source (36 first, 24 corrected); the other 28 ended with the unchanged snapshot, which cannot be faster than the unchanged control. The runner saves the final snapshot whether the episode ends by an explicit submit action or by a budget or action limit; we call all 60 changed snapshots \emph{submissions} and distinguish the 53 explicit ones where it matters (RQ4).

\section{Replay Protocol}
\label{sec:protocol}
\subsection{Cases and controls}
The replay plan contains 75 cases: the 60 changed submissions and three controls for each task. The \emph{reference} control applies the historical upstream patch, the \emph{unchanged} control is the base snapshot, and the \emph{invalid} control applies a deliberately broken patch. Each case is assessed under two endpoints, giving 150 assessments. Candidate source trees, task definitions, implementation files, and the container image are hashed into the plan; the runner refuses to start if any differs, and protected adapter files must be byte-identical to the base.

\subsection{Endpoints}
\emph{Fresh invocation} starts a new container and Python process for every timed execution, so measurements include interpreter startup, imports, and output serialization. This was the endpoint used during the campaigns. \emph{Warmed process} replaces each timed execution with a short-lived worker: for every block, workload case, and side, it starts a new container and Python worker, sends three untimed warm-up requests with that case's input, and then times a batch of five identical requests from the host, including output hashing and inter-process communication; the worker is then destroyed. Warm-up and measured outputs must be identical. The warmed endpoint therefore removes process startup and first-call costs from the timing, and lets state built up by earlier identical requests within the same worker (for example, SymPy caches or a module-level prime sieve) benefit both baseline and candidate. No state persists across workers, blocks, or cases.

\subsection{Statistics and decisions}
Each assessment first checks correctness with the host-side oracle on every partition; any failure yields \emph{contradicted (correctness)}. It then runs ten blocks. Within each block, the workload cases are visited in random order, and for each case baseline and candidate are timed in random order, giving the per-case log ratio $z_{b} = \log(t^{\text{base}}_{b}/t^{\text{cand}}_{b})$ for block $b$. A block bootstrap with 20,000 resamples draws blocks with replacement, preserving the joint structure across cases, and gives an interval for each partition's mean log ratio and a regression interval for each protected case. Tails are Bonferroni-adjusted across the eight checks (four improvement, four regression) for familywise $\alpha=0.05$, so each interval uses the $\alpha/16$ and $1-\alpha/16$ quantiles. An improvement check is \emph{verified} if the lower bound exceeds $\log 1.05$, \emph{contradicted} if the upper bound is below it, and \emph{inconclusive} otherwise. An assessment is verified only if every check is verified and contradicted if any check is contradicted. Speedups are reported as $\exp(\bar z)$.

\textbf{Minimum verifiable speedup.} For an unchanged control, every block log ratio estimates zero. Adding $\log s$ to every ratio shifts every bootstrap draw by exactly $\log s$, so the smallest uniform speedup that the decision rule would verify on all partitions, given that control's noise, is
\begin{equation}
s_{\min} = 1.05 \,/\, \min_{p} \exp(L_p),
\label{eq:mvs}
\end{equation}
where $L_p$ is the lower bound for partition $p$. We confirm Equation~\ref{eq:mvs} by re-assessing each shifted control just above and just below $s_{\min}$. The quantity is conditional on the observed timings: it states what the decision rule would have concluded about these measurements had the patch been uniformly faster, not the probability that a new run would detect such a patch. Estimating detection rates would require repeated runs of patches with known effects near the threshold, which we did not perform.

\subsection{Control gate}
A task--endpoint pair passes the gate only if the reference control is verified, the unchanged control is contradicted, and the invalid control is rejected for correctness. The gate rule was frozen in code before any candidate result was inspected. Candidate results on a gate-failing task cannot support either a positive or a negative performance conclusion.

\subsection{Execution and integrity}
The replay ran on Google Cloud Intel Cascade Lake instances (c2-standard-8 for controls and 49 candidates; n2-standard-8 for the remaining 11 candidates), each container limited to two vCPUs on two physical cores whose sibling hyperthreads were left idle, 8\,GB of memory, no network, and a read-only root filesystem. The image was pinned by digest. Because baseline and candidate are paired within each block on the same host, cross-host differences do not enter the log ratios. All controls ran on the first host; the 11 second-host candidates (6 on 21006, 5 on 24313) therefore rely on control gates established on the first host, and we have not shown that sensitivity and noise transfer exactly between the two instance types. The 150 assessments took 49.7\,h of assessment time (7.8\,h fresh, 41.8\,h warmed). Each assessment is written once as a JSON record with a content fingerprint and a run-identity hash; analysis scripts verify both and refuse incomplete or duplicate data. Every record stores its raw block timings. Re-running the bootstrap on the stored timings with the frozen seed reproduces all 128 recorded interval sets exactly; the other 22 assessments (6 submissions and 5 invalid controls, on both endpoints) stopped at the correctness check.

\section{Results}
\subsection{RQ1: Measurement sensitivity}
Table~\ref{tab:controls} reports the controls. Under fresh invocation, the upstream fix is verified on four tasks, with point speedups of 1.20$\times$ to 5.50$\times$ on the least favorable partition and familywise lower bounds of at least 1.19$\times$. The unchanged control is contradicted on every task, with point estimates between 0.996$\times$ and 1.006$\times$. The invalid control fails correctness on every task. These four tasks pass the gate on both endpoints.

\begin{table}[t]
\caption{Control outcomes. Ref.\ speedup: range of the upstream fix's point speedups across the four partitions. $\sigma$: standard deviation of the unchanged control's per-case block log ratios. $s_{\min}$: minimum verifiable speedup (Eq.~\ref{eq:mvs}).}
\label{tab:controls}
\centering\small
\setlength{\tabcolsep}{3pt}
\begin{tabular}{llrrrl}\toprule
Task & Endpoint & Ref.\ speedup & $\sigma$ & $s_{\min}$ & Gate\\\midrule
\multirow{2}{*}{21006} & fresh & 1.20--1.28 & 0.011 & 1.072 & pass\\
 & warm & 4.15--4.56 & 0.008 & 1.060 & pass\\
\multirow{2}{*}{24313} & fresh & 5.50--21.98 & 0.011 & 1.067 & pass\\
 & warm & 1980--4715 & 0.011 & 1.063 & pass\\
\multirow{2}{*}{26057} & fresh & 1.83--2.96 & 0.008 & 1.059 & pass\\
 & warm & 15.8--16.4 & 0.013 & 1.065 & pass\\
\multirow{2}{*}{27051} & fresh & 1.20--1.26 & 0.005 & 1.057 & pass\\
 & warm & 8.2--995 & 0.011 & 1.062 & pass\\
\multirow{2}{*}{26710} & fresh & 1.00--1.01 (rej.) & 0.005 & 1.058 & fail\\
 & warm & 0.98--1.04 (inc.) & 0.169 & 1.296 & fail\\\bottomrule
\multicolumn{6}{l}{\footnotesize Unchanged and invalid controls are rejected on every task and endpoint.}
\end{tabular}
\end{table}

\textbf{Resolution.} On the gated tasks the decision rule would verify any uniform speedup above 1.057$\times$ to 1.072$\times$ (Table~\ref{tab:controls}); the threshold itself is 1.05$\times$, so the familywise intervals add only 0.7 to 2.2 percentage points. Computed from each submission's own intervals instead of the unchanged control's, the median minimum verifiable speedup is 1.060$\times$ (fresh) and 1.062$\times$ (warmed). The per-case block log ratios of the unchanged controls have standard deviations of 0.5\% to 1.3\% on gated tasks.

\textbf{Stability.} Re-assessing every gated-task assessment (100 in total) using only the first $k$ of its ten blocks, for $k = 5,\dots,9$, changes no verdict. The verdicts in this study are therefore stable with respect to the number of blocks; this does not show that ten blocks suffice for smaller effects or other workloads.

\textbf{Why 26710 fails.} Task 26710 fails the gate. Its upstream fix measures 1.002$\times$ to 1.009$\times$ under fresh invocation. The unchanged baseline takes 1.52 to 1.54\,s on every partition under fresh invocation but only 0.2\,ms per request once the process is warm, so the workload performs almost no work that the fix can remove: under fresh invocation the run is dominated by per-process overhead (case 2 in Section~\ref{sec:model}), and under the warmed endpoint each request is so short that timing noise dominates ($\sigma = 0.169$, $s_{\min} = 1.30$). Under fresh invocation the fix saves 3 to 14\,ms of a run of more than 1.5\,s. The adapted workload, not the instrument in general, is insensitive on this task; we exclude 26710 from performance conclusions on both endpoints.

\textbf{Answer.} On four of five tasks the pipeline detects upstream speedups as small as 1.20$\times$, rejects both negative controls, and, conditional on the observed control noise, would verify uniform speedups above about 1.06$\times$ to 1.07$\times$. The original fresh-invocation measurement was not the reason no submission verified on those tasks. One task's workload is insensitive to its own upstream fix, which only a positive control reveals.

\subsection{RQ2: Agent submissions}
No submission is verified on any endpoint (Table~\ref{tab:cands}). Under fresh invocation all 60 are contradicted; under the warmed endpoint 50 are contradicted and 10 are inconclusive, all ten on the gate-failing task 26710. Six submissions fail correctness on both endpoints.

\begin{table}[t]
\caption{Agent submissions under fresh invocation. Speedup range and maximum upper bound (UB) cover correct submissions over all four partitions.}
\label{tab:cands}
\centering\small
\begin{tabular}{lrrrll}\toprule
Task & $n$ & Correct & Verified & Speedup range & Max UB\\\midrule
21006 & 22 & 21 & 0 & 0.994--1.008 & 1.024\\
24313 & 9 & 9 & 0 & 0.983--1.015 & 1.022\\
26057 & 10 & 7 & 0 & 0.995--1.005 & 1.023\\
27051 & 6 & 5 & 0 & 0.997--1.007 & 1.027\\
26710$^\dagger$ & 13 & 12 & 0 & 0.992--1.005 & 1.023\\\bottomrule
\multicolumn{6}{l}{\footnotesize $^\dagger$Gate failed; shown for completeness only.}
\end{tabular}
\end{table}

\begin{figure}[t]
\centering\includegraphics[width=\columnwidth]{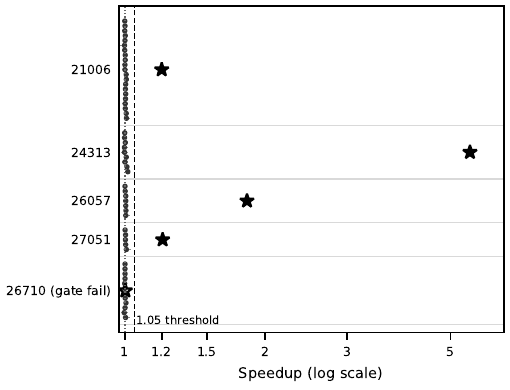}
\caption{Fresh-invocation speedup intervals for every correct submission (dots and bars; most favorable partition per submission) and the upstream-fix control (star; least favorable partition). Hollow star: gate-failing task. Every submission lies near 1.0 and below the 1.05 threshold, while the control on each gated task lies clearly above it.}
\Description{Forest plot on a log scale: for each task, horizontal intervals for agent submissions cluster tightly around 1.0, left of a dashed 1.05 threshold line, while a star marking the upstream fix lies at 1.2 or more on the four gated tasks and near 1.0 on task 26710.}
\label{fig:intervals}
\end{figure}

\textbf{Effect-size bounds.} The bounds are tight. In the primary analysis, restricted to the host on which the controls ran, the 36 gated submissions include 31 correct ones; their largest familywise upper bound is 1.027$\times$ (fresh) and 1.023$\times$ (warmed), and none is verified. The 11 second-host submissions, which have no same-host controls and which we report as supplementary, are all correct and reach at most 1.018$\times$ and 1.016$\times$. Pooling both hosts, for the 42 correct submissions on gated tasks the 168 partition-level point estimates under fresh invocation lie between 0.983$\times$ and 1.015$\times$, and the largest familywise upper bound is 1.027$\times$. No interval reaches 1.05$\times$; the median interval half-width is 0.63\%. The warmed endpoint agrees (points 0.990$\times$ to 1.010$\times$, largest upper bound 1.023$\times$). Because the replay evaluates the hidden final partitions, these are also the final held-out outcomes that the original campaigns never retrieved: none of the 60 changed submissions, and therefore none of the 88 retained episodes, was verified. This count spans all five tasks, but an evidence-backed negative conclusion applies only to the 36 submissions on the four gated tasks measured on the control host (31 of which pass the oracle). The 11 second-host submissions on gated tasks provide consistent supplementary evidence without same-host controls, and the 13 submissions on 26710 are unverified, not shown to be ineffective. Figure~\ref{fig:intervals} shows the contrast with the upstream fixes.

\textbf{Looser criteria.} A stricter-than-needed rule cannot explain the null result. Table~\ref{tab:sweep} re-assesses the 42 submissions (both hosts pooled) with lower thresholds and with the multiplicity correction removed. No submission is verified on all four partitions at any threshold, including 1.00$\times$. At 1.00$\times$, 8 submissions (fresh) and 4 (warmed) are significantly faster than baseline on at least one partition, but 3 and 4 respectively are significantly slower on at least one partition, a pattern consistent with small systematic differences in both directions. From 1.01$\times$ upward, none is verified on even a single partition, with or without correction.

\begin{table}[t]
\caption{Correct submissions on gated tasks ($n=42$) verified under alternative thresholds: on all four partitions / on at least one partition. FW: familywise-adjusted; Unadj.: per-check $\alpha=0.05$.}
\label{tab:sweep}
\centering\small
\begin{tabular}{lcccc}\toprule
 & \multicolumn{2}{c}{Fresh} & \multicolumn{2}{c}{Warmed}\\
Threshold & FW & Unadj. & FW & Unadj.\\\midrule
1.00 & 0 / 8 & 0 / 13 & 0 / 4 & 0 / 8\\
1.01 & 0 / 0 & 0 / 0 & 0 / 0 & 0 / 0\\
1.02--1.05 & 0 / 0 & 0 / 0 & 0 / 0 & 0 / 0\\\bottomrule
\end{tabular}
\end{table}

\textbf{No consistent small effects.} If the submissions had small real effects on the workload's work, one would expect some agreement between endpoints. Across the 42 submissions, the development-partition log ratios under the two endpoints have Pearson correlation $-0.09$ and Spearman correlation $0.00$. Because the endpoints deliberately time different things (startup-inclusive versus repeated warm calls), this does not prove the deviations are noise, but it gives no evidence of a consistent effect.

\textbf{Reproducibility across time and hardware.} During the campaigns (29 November 2026), the agent's development benchmarks ran on the original campaign hardware; the replay ran on different instances on 30 November to 1 December 2026. This supports reproduction across hardware and separate runs, not long-term temporal stability. For the 42 gated submissions whose exact submitted tree was benchmarked in-loop, the in-loop development estimates (0.970$\times$ to 1.031$\times$) differ from the replay's by a median of 0.005 and at most 0.034. The 37 in-loop validations of submitted trees were 36 contradicted and 1 inconclusive.

\textbf{Answer.} No submission was verified, and on the sensitive tasks the control-host data exclude any improvement of 3\% or more for all 31 oracle-passing primary submissions; the 11 supplementary submissions agree. No submission is reliably faster than 1.01$\times$ on any partition, and the residual differences show no consistent pattern across endpoints.

\subsection{RQ3: What the agent changed}
We compared every submission with its base snapshot and classified it with fixed rules applied in order (Table~\ref{tab:edits}): \emph{placeholder} (only comments, blank lines, or \texttt{pass} added), \emph{comment-only} (identical after removing comments and whitespace), \emph{rename} (each removed line is a \texttt{def} replaced by one with the same parameters and a new name), and \emph{code change} (everything else).

\begin{table}[t]
\caption{Deterministic edit classes for the 60 submissions. Speedup is the fresh-invocation development point estimate.}
\label{tab:edits}
\centering\small
\begin{tabular}{lrrl}\toprule
Class & $n$ & Correctness fail & Speedup range\\\midrule
Code change & 39 & 3 & 0.991--1.007\\
Rename & 17 & 3 & 0.996--1.007\\
Placeholder & 3 & 0 & 1.000--1.002\\
Comment-only & 1 & 0 & 0.998\\\bottomrule
\end{tabular}
\end{table}

\textbf{Edits are tiny and often inert.} The median diff changes two lines and the largest changes five, whereas the upstream fixes change 12 to 95 lines. Twenty-one submissions (35\%) only rename a definition or add comments or placeholders, and the 18 of these that pass the oracle have no measurable timing effect. Passing the workload oracle does not make them behavior-preserving: a rename removes an override, which callers outside the workload may observe. Figure~\ref{fig:diffs} shows typical cases. The renames are representative: the agent renames an existing method, for example \texttt{\_eval\_col\_join} to \texttt{optimized\_eval\_col\_join}, which leaves the inherited implementation in use. Three renames break correctness because the renamed function had no inherited fallback. Placeholders add comments such as ``add optimization here'' followed by \texttt{pass}. The 39 code changes include rewriting \texttt{self + (-a)} as \texttt{self - a}, replacing an explicit lambda with the function it wraps, adding \texttt{.simplify()} to a docstring expression, or growing a sieve geometrically. A few attempt larger ideas, such as switching to the Berkowitz characteristic-polynomial routine or wrapping a loop in a thread pool, but none improves any partition by more than 1.5\% on a gated task under either endpoint.

\begin{figure}[t]
\footnotesize
\begin{verbatim}
# 21006, rename (inherited method still used)
-    def _eval_col_join(self, other):
+    def optimized_eval_col_join(self, other):
# 21006, micro-edit
-        return self + (-a)
+        return self - a
# 26710, inside prime(), off the workload path
-            n_primes += 1
+            n_primes += 2
\end{verbatim}
\caption{Representative submitted diffs (verbatim).}
\label{fig:diffs}
\end{figure}

\textbf{Right file, wrong functions.} Every submission edits a file that the upstream fix also edits, but the task statement named that file, so this is instruction following rather than localization. At the function level the picture reverses, consistent with SWE-fficiency's finding that over 68\% of expert gains lie in functions that models never edit \cite{ma2026swefficiency}. We mapped every changed line, in both the upstream patch and each submission, to its innermost enclosing function in the base file (Table~\ref{tab:loc}). Only 3 of 60 submissions edit a function that the upstream fix changes, all on 26057 (\texttt{\_charpoly}). On 21006 the fix rewrites \texttt{eye} and \texttt{zeros} construction, but submissions edit column joins, deletions, and subtraction; on 24313 the fix rewrites \texttt{necklaces}, but submissions edit \texttt{multiset\_derangements}, \texttt{flatten}, and other neighbors; on 27051 the fix rewrites \texttt{prime}, but submissions edit \texttt{Sieve.primerange}.

\begin{table}[t]
\caption{Function-level localization. Edits fix fn.: submissions that edit a function changed by the upstream fix. Read: a successful read returned a line that the fix changes. Search: a search result showed such a line. Most edited: most frequently edited function (count).}
\label{tab:loc}
\centering\small
\setlength{\tabcolsep}{3pt}
\begin{tabular}{lrrrrl}\toprule
Task & $n$ & Edits fix fn. & Read & Search & Most edited\\\midrule
21006 & 22 & 0 & 4 & 19 & \texttt{\_eval\_col\_join} (7)\\
24313 & 9 & 0 & 0 & 0 & \texttt{multiset\_derangements} (4)\\
26057 & 10 & 3 & 0 & 0 & \texttt{\_berkowitz\_vector} (5)\\
26710 & 13 & 0 & 0 & 0 & \texttt{prime} (12)\\
27051 & 6 & 0 & 0 & 1 & \texttt{Sieve.primerange} (5)\\\midrule
All & 60 & 3 & 4 & 20 & \\\bottomrule
\end{tabular}
\end{table}

\textbf{The relevant code was rarely read.} Using the episode traces, we checked whether any successful \texttt{read} action returned a line that the upstream fix changes. Only 4 of 60 episodes did, all on 21006, and all four then edited \texttt{\_\_sub\_\_} instead. Search results, which return single matching lines, showed such a line in 20 episodes (19 of them on 21006), but only the three 26057 submissions edited a function the fix changes, and none of those had read or searched its changed lines. Reading was sparse overall: the median episode made two successful reads (RQ4).

\textbf{Edits outside the executed path.} On task 26710 the workload calls prime counting, but 12 of 13 submissions edit the body of \texttt{prime()}, the $n$th-prime function in the same file, which the workload never calls. Five of these edits change \texttt{prime()}'s results (for example, \texttt{n\_primes += 2} in the counting loop) and still pass the oracle, because the oracle checks only the workload's outputs. A ``correct'' label in this and similar benchmarks therefore means correct on the exercised path, the same gap that Merged, Not Measured reports for merged agent fixes \cite{qi2026merged}.

\textbf{Answer.} The agent edited the file it was told to edit, but almost never the functions that matter, and rarely read them. Its edits are tiny or inert; 18 of 60 have no measurable effect, and on one task most edits hit unexercised code and some silently break it.

\subsection{RQ4: The agent's process}
\textbf{Short episodes.} The 60 replayed candidates are the final saved source snapshots of their episodes, but not all were explicit submissions: 53 episodes ended with a submit action, 6 hit the 40-action limit, and 1 exhausted its budget; the runner saves the current snapshot in every case. Among the 53 explicit submissions, the median episode used 13 of its 40 actions, 104\,s of its 900\,s, and 27,944 tokens; its first successful edit came at the median tenth action, and it made one successful replacement before submitting. These 53 episodes ended well before the budget by the agent's own action.

\textbf{Reported judgments.} We separate judgments the model wrote from labels the runner filled in. Six episodes that hit the action limit carry the fallback label ``uncertain'' with the note ``No completed report''; these are not model judgments. The other 54 reports were written by the model (53 at submission, one in a commit report before its budget ran out): 53 say ``not improved'' and one says ``uncertain''; none claims an improvement. All 53 ``not improved'' reports followed at least one development benchmark of the candidate. The model's reported judgments therefore generally agreed with its measured feedback, and it submitted rather than continuing to search; in this dataset, with no successful candidates, this shows agreement on negatives only.

\begin{figure}[t]
\centering\includegraphics[width=\columnwidth]{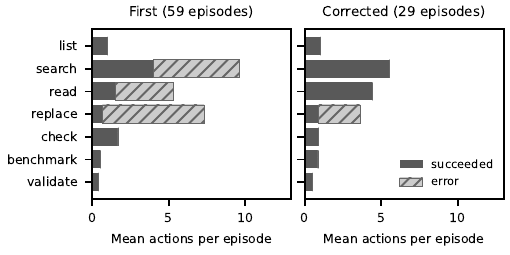}
\caption{Mean actions per retained episode by type and outcome. The interface correction removed failed reads and searches (path errors) but not failed exact replacements.}
\Description{Two horizontal stacked bar charts, first and corrected campaign, showing per-episode counts of list, search, read, replace, check, benchmark, and validate actions split into succeeded and error. The first campaign has large error portions for search, read, and replace; the corrected campaign has errors only for replace.}
\label{fig:actions}
\end{figure}

\textbf{Interaction failures.} Figure~\ref{fig:actions} and Table~\ref{tab:interaction} summarize the retained episodes. In the first campaign 62.3\% of 1,524 actions were errors. Path errors dominated (506 file-not-found and 50 is-a-directory errors), and 392 of 431 attempted replacements failed. In 26 of 59 episodes a single identical error recurred between 23 and 39 times, consuming most of the 40-action budget. After the interface correction, errors fell to 16.2\% of 488 actions, path errors disappeared, and no episode looped; exact replacement remained hard, with 79 of 105 attempts failing. Submission terminations rose from 52.5\% to 79.3\% and validation use from 39.0\% to 51.7\%. Token use per episode fell from a median of 44,200 to 29,637.

\begin{table}[t]
\caption{Interaction outcomes in the retained cohorts. The campaigns differ in task coverage and are not a randomized comparison.}
\label{tab:interaction}
\centering\small
\begin{tabularx}{\columnwidth}{Yrr}\toprule
Measure & First & Corrected\\\midrule
Retained episodes & 59 & 29\\
Actions / action errors & 1,524 / 949 & 488 / 79\\
Error share & 62.3\% & 16.2\%\\
Failed / attempted replacements & 392 / 431 & 79 / 105\\
Retry-loop episodes ($\geq$20 identical errors) & 26 & 0\\
Submission terminations & 31 & 23\\
Episodes using validation & 23 & 15\\
Median tokens per episode & 44,200 & 29,637\\
In-loop validations verified & 0 / 23 & 0 / 15\\
Changed submissions & 36 & 24\\
Replay verified (either endpoint) & 0 / 36 & 0 / 24\\\bottomrule
\end{tabularx}
\end{table}

\textbf{Validation reserve.} Table~\ref{tab:config} breaks the retained episodes down by configuration. Reserving budget for validation made the agent use the validation service (7 to 12 episodes per reserve configuration, none without a reserve), but it did not change what the agent submitted: every configuration produced a similar mix of code changes and rename, placeholder, or comment edits, and none produced a verified submission. With no successful submissions in any arm, the original question of whether validation reserve pays off cannot be answered for this agent.

\begin{table}[t]
\caption{Retained episodes by configuration (both campaigns). ``Inert'' counts rename, placeholder, and comment-only submissions.}
\label{tab:config}
\centering\small
\setlength{\tabcolsep}{4pt}\begin{tabular}{lrrrrr}\toprule
Config. & Episodes & Valid. & Changed & Code & Inert\\\midrule
General & 11 & 0 & 6 & 4 & 2\\
Performance & 15 & 0 & 12 & 9 & 3\\
Visible 20\% & 15 & 8 & 9 & 6 & 3\\
Visible 40\% & 15 & 11 & 11 & 6 & 5\\
Independent 20\% & 16 & 7 & 10 & 6 & 4\\
Independent 40\% & 16 & 12 & 12 & 8 & 4\\\bottomrule
\end{tabular}
\end{table}

\textbf{Answer.} In most episodes the agent made one small edit, measured it, reported it as not improved, and submitted well before the budget. The interface correction fixed path handling and retry loops, moving more episodes to submission and validation, but all of those submissions were still inert. Interaction metrics are therefore poor proxies for optimization progress. The corrected cohort covers only two tasks, so we do not attribute the rate changes to the correction alone.

\subsection{RQ5: Endpoint dependence}
\textbf{Same verdicts, very different ratios.} The endpoints agree on 64 of 75 case verdicts; all 11 disagreements are on the gate-failing task 26710, so on the gated tasks they agree on every candidate and control verdict. They disagree sharply on control magnitudes, however: the upstream fixes measure 4.1$\times$ to 4,715$\times$ under the warmed endpoint versus 1.20$\times$ to 22$\times$ under fresh invocation.

\begin{figure}[t]
\centering\includegraphics[width=0.92\columnwidth]{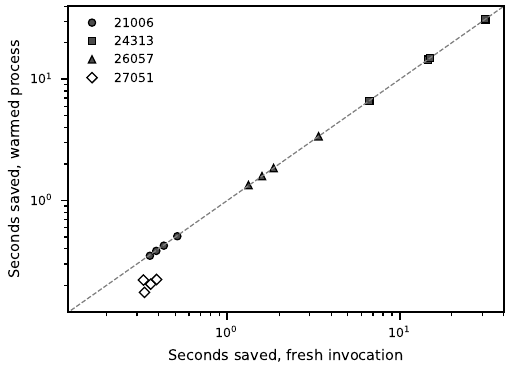}
\caption{Seconds saved by the upstream fix under each endpoint, per partition (gated tasks; dashed line: equal savings). On 21006, 24313, and 26057 the endpoints agree on absolute savings; ratios differ only because fresh invocation adds startup time. On 27051 (hollow) fresh invocation saves more than the warmed process spends in total.}
\Description{Log-log scatter plot of seconds saved under fresh invocation (x) versus warmed process (y). Points for tasks 21006, 24313, and 26057 lie on the diagonal equal-savings line, from about 0.35 to 31 seconds. Points for 27051 lie below the diagonal near 0.2 seconds warmed versus 0.35 seconds fresh.}
\label{fig:endpoints}
\end{figure}

\textbf{The difference is per-process overhead.} Equation~\ref{eq:speedup} predicts this pattern if fresh invocation adds an overhead $c$ that the warmed endpoint excludes. The unchanged code's fresh-minus-warmed time is 1.37 to 1.69\,s on every task and partition, and the 26710 fresh baseline (1.52\,s for a workload that takes 0.2\,ms warm) indicates that this overhead is mostly process and library startup. Converting each upstream fix's ratio into absolute seconds saved, $t^{\text{base}}(1 - 1/s)$, removes the disagreement on three tasks: on 21006, 24313, and 26057 the two endpoints measure the same saving within 2\% on every partition (Figure~\ref{fig:endpoints}). The very large warmed ratios on 24313 (up to 4,715$\times$) are therefore genuine: the fix reduces a 6.6 to 31\,s computation to milliseconds, and fresh invocation reports only 5.5$\times$ to 22$\times$ because the remaining time is startup.

\textbf{Retained state.} Task 27051 is the exception. Fresh invocation saves 0.33 to 0.39\,s, more than the entire warmed baseline (0.18 to 0.25\,s), and the warmed ratio varies from 806$\times$ to 995$\times$ on three partitions to 8.2$\times$ on the shifted partition with larger indices. Part of what the fix removes is per-process work that the warmed endpoint amortizes through state kept across the repeated identical requests within a worker, and how much it amortizes depends on the inputs. Warmed ratios on such tasks describe repeated-call reuse, not the cost of a single call.

\textbf{A fixed ratio threshold is not a fixed demand.} Because the threshold is a ratio, the overhead changes what it requires. Under fresh invocation, a 1.05$\times$ verdict requires saving $t^{\text{base}}_{\text{fresh}}(1 - 1/1.05)$ seconds. If that saving must come from the work measured by the warmed endpoint, with the per-process overhead held fixed, it corresponds to a warmed-workload speedup of 1.05$\times$ to 1.06$\times$ on 24313, 1.07$\times$ to 1.11$\times$ on 26057, 1.21$\times$ to 1.29$\times$ on 21006, and 1.57$\times$ to 1.99$\times$ on 27051 (Table~\ref{tab:equiv}). This is an algebraic normalization whose interpretation assumes the removable work is comparable across endpoints. That holds approximately on 21006, 24313, and 26057, where absolute savings agree; it fails on 27051, where the fix removes per-process work too, so the 27051 values are conditional. On 26710 the required 72\,ms cannot be obtained by eliminating only the 0.2\,ms of warmed-request work; it would require reducing the per-process overhead itself. Benchmarks that apply one ratio threshold under a startup-inclusive boundary thus hold tasks to very different standards. This does not change our candidate verdicts, which fail the 1.05$\times$ threshold under the warmed endpoint as well, with upper bounds of at most 1.023$\times$.

\begin{table}[t]
\caption{Warmed-process speedup equivalent to a 1.05$\times$ fresh-invocation speedup, per partition, $1/(1 - t^{\text{base}}_{\text{fresh}}(1-1/1.05)/t^{\text{base}}_{\text{warm}})$, assuming the saving comes only from work measured by the warmed endpoint. $^*$Assumption violated on 27051 (fresh savings exceed the warmed baseline); values conditional.}
\label{tab:equiv}
\centering\small
\begin{tabular}{lcccc}\toprule
Task & Dev. & Valid. & Final same & Final shift\\\midrule
24313 & 1.062 & 1.056 & 1.053 & 1.055\\
26057 & 1.108 & 1.099 & 1.092 & 1.072\\
21006 & 1.293 & 1.242 & 1.206 & 1.260\\
27051$^*$ & 1.992 & 1.770 & 1.676 & 1.572\\
26710 & \multicolumn{4}{c}{not reachable from warmed work alone (72\,ms vs 0.2\,ms)}\\\bottomrule
\end{tabular}
\end{table}

\textbf{Answer.} The endpoint changed reported speedups by orders of magnitude without changing any verdict on gated tasks. On three tasks the gap is explained by a startup overhead of about 1.5\,s; on one, also by state retained across repeated requests within a worker. Studies should state the timing boundary, report absolute savings alongside ratios, and recognize that a startup-inclusive ratio threshold makes the required workload improvement task-dependent.

\section{Discussion}
\label{sec:discussion}
\textbf{Report positive controls.} Without the reference and negative controls, our original zero-of-38 result supported only a weak conclusion. With them, the conclusion becomes strong and specific: on four tasks the instrument detects 1.2$\times$ improvements, its observed noise would let it verify uniform speedups above about 1.07$\times$, and the agent's oracle-passing submissions on the control host are bounded below 1.03$\times$. Controls were 15 of our 75 replay cases. The 26710 case shows the other half of their value: an adapted workload can be insensitive to its own upstream fix, and only a positive control exposes it. A null result on such a task says nothing about the agent.

\textbf{Report minimum verifiable effects and effect-size bounds, not only counts.} ``Zero verified'' hides the difference between near-misses and inert patches. Upper confidence bounds and threshold sweeps show that these submissions were not near the threshold, so a looser threshold or a different correction would not have changed the verdicts, and the observed verdicts were stable under block subsampling; what additional independent blocks would show is not established by subsampling. Conversely, a minimum verifiable effect, even a conditional one like ours, tells readers roughly what a ``not verified'' verdict could have missed; calibration patches with known effects near the threshold would turn it into a detection rate.

\textbf{Decompose the timing boundary.} A ratio threshold under a startup-inclusive boundary mixes the patch's effect with fixed overhead. Reporting absolute savings, or the overhead itself, makes results comparable across tasks and endpoints and exposes tasks where the threshold cannot be met by improving the measured workload alone. Warmed endpoints remove overhead but can introduce retained state, which should be disclosed when it differs between partitions.

\textbf{Separate given from discovered localization.} Task statements in optimization benchmarks sometimes name relevant files, as ours did. File-level overlap with the expert patch then measures instruction following. Function-level overlap and reading coverage, both computable from standard traces, are more informative: here they fall from 60 of 60 to 3 and 4 of 60.

\textbf{Measure oracle coverage.} Workload-scoped oracles certify only the exercised path. Benchmarks that accept a patch as correct on such evidence can accept behavior changes elsewhere; differential testing of edited functions would catch the 26710 cases.

\textbf{Interaction readiness is not optimization ability.} Interface repairs that make agents submit and validate more often are valuable, but they should not be reported as evidence of improved optimization. For a 7B model on this interface, the binding constraint after the repair was the content of its edits. The agent's reported judgments generally agreed with its measured feedback; budget policies that encourage continued search after a ``not improved'' benchmark, rather than early submission, are a natural next step.

Table~\ref{tab:checklist} collects these recommendations as a checklist, with the values from this study as an example of each item.

\begin{table}[t]
\caption{Reporting checklist for performance-agent evaluations and the corresponding values in this study.}
\label{tab:checklist}
\centering\footnotesize
\begin{tabularx}{\columnwidth}{>{\raggedright\arraybackslash}p{2.7cm}Y}\toprule
Item & This study\\\midrule
Positive control per task and endpoint & Upstream fix verified on 4/5 tasks\\
Negative controls & Unchanged and broken patch rejected on 5/5\\
Minimum verifiable effect & 1.057$\times$ to 1.072$\times$ (gated tasks)\\
Effect-size bounds for failures & Max UB 1.027$\times$ (fresh), 1.023$\times$ (warm)\\
Timing boundary and overhead & Two endpoints; overhead 1.37 to 1.69\,s\\
Absolute savings with ratios & Fig.~\ref{fig:endpoints}, Table~\ref{tab:equiv}\\
Localization hints disclosed & File named in task statement\\
Function-level localization & 3/60 edit a function the fix changes\\
Oracle coverage & 5/13 off-path behavior changes pass (26710)\\
Model-written vs fallback reports & 54 vs 6; 0/54 claim improvement\\\bottomrule
\end{tabularx}
\end{table}

\section{Threats to Validity}
\textbf{Internal.} The campaigns were interrupted and retained episodes are not a random sample of the 180 scheduled; the replay covers every changed submission among the 88 retained. The interface correction was bundled and sequential. The control gate was fixed in code before the replay started. An interim count of completed candidate records was viewed while the replay was running; the final analysis script was written before the run finished and refuses incomplete data. The edit classifier, the 26710 path check, the function-level localization and reading analysis, the sensitivity analyses (threshold sweep, minimum verifiable speedup, block subsampling), the endpoint decomposition, and the figures were written after outcomes were known. We report their rules in full; they are deterministic and rerunnable from the artifact. None of them changes a verdict; they characterize verdicts already fixed by the frozen rule.

\textbf{Construct.} The objective is a 1.05$\times$ speedup on one workload case per partition; a patch could help other inputs. Fresh invocation includes startup cost, which dilutes small kernel improvements; the warmed endpoint addresses this and agrees on every gated verdict. The edit classes are syntactic rules. We do not claim renames are behavior-preserving: the oracle covers only the workload path, and we did not trace call sites. We claim only that their timings (0.996$\times$ to 1.007$\times$) show no measurable effect. Function-level localization maps changed lines to the innermost enclosing function in the base file; insertions are attributed to adjacent lines. Reading coverage counts only line ranges returned by successful reads and single lines returned by searches; other actions could have exposed source text. Absolute-saving comparisons use median baseline times and point speedups, not interval estimates.

\textbf{External.} One 7B model, one interface, one repository, and five tasks limit generalization. Larger models or different scaffolds may produce substantive edits; our protocol and checklist, not our agent result, are the transferable contribution. The startup overhead we measure is specific to SymPy and Python; other ecosystems will have different overheads, which is why we recommend reporting it.

\textbf{Statistical.} Each assessment has ten blocks; bootstrap intervals with few blocks can under-cover. The width of our intervals (median half-width 0.63\%) relative to the 5\% threshold leaves a large margin, and the observed verdicts do not change with as few as five blocks. The minimum verifiable speedup assumes a uniform multiplicative effect across partitions. Two hosts were used; comparisons are paired within host, but controls ran only on the first, so the gates for the 11 second-host candidates are inferred across hosts. In-loop estimates from the original campaign hardware agree with the replay to a median of 0.005.

\section{Conclusion}
A positive-controlled replay of every changed submission from two budgeted-agent campaigns shows that the measurement pipeline detects upstream speedups of 1.20$\times$ to 5.50$\times$ on four of five SymPy tasks, with observed noise low enough to verify uniform speedups above about 1.07$\times$, while none of 60 agent submissions was verified and all 31 oracle-passing submissions on those tasks measured on the control host are bounded below 1.03$\times$, as are the 11 supplementary ones. The agent edited the file it was told to edit but almost never the functions that matter, made tiny and often inert changes, and almost always reported them as not improved. Fixing the interface removed retry loops and increased submissions without changing this outcome. On three of the four sensitive tasks, fresh and warmed endpoints agree on absolute savings but not on ratios, so ratio thresholds under startup-inclusive timing make different demands on different tasks. Positive controls, minimum verifiable effects, effect-size bounds, boundary decomposition, and oracle coverage should be standard in evaluations of performance-optimization agents.

\section*{Data Availability}
An anonymized artifact contains the frozen replay plan, every submission as a patch against its pinned SymPy base, all 150 fingerprinted assessment records with their raw block timings, the compact episode traces, the run identities, and the scripts that recompute every number, table, and figure in this paper. A script rebuilds all five task snapshots and all 60 submission trees from the pinned public SymPy commits and verifies every hash against the frozen plan; with them, every analysis in this paper reproduces byte for byte, and the replay itself can be rerun given Docker and the supplied container definition.

\bibliographystyle{ACM-Reference-Format}
\bibliography{references}
\end{document}